\RequirePackage[T1]{fontenc}
\documentclass[journal]{IEEEtran}
\usepackage{amsmath,amssymb}
\usepackage{booktabs}
\usepackage{graphicx}
\usepackage{cite}
\usepackage[hyphens]{url}
\usepackage{xurl}
\usepackage[hidelinks]{hyperref}
\usepackage{algorithm}
\usepackage{algpseudocode}

\newtheorem{theorem}{Theorem}
\newtheorem{proposition}{Proposition}
\newtheorem{definition}{Definition}

\newcommand{\Emax}{E_{\max}}
\newcommand{\Ex}{\mathbb{E}}
\newcommand{\NMW}{N_{\mathrm{MW}}}
\newcommand{\WLP}{W^{\mathrm{LP}}}
\makeatletter
\algnewcommand{\LongState}[1]{\State\parbox[t]{\dimexpr\linewidth-\ALG@thistlm}{\strut\hangindent=1em\hangafter=1 #1\strut}}
\makeatother

\begin{document}
\bstctlcite{IEEEexample:BSTcontrol}

\title{Inventory-Position Reduction for Battery Offers Under Linear-Ramp Dispatch}
\author{Fanxing~Ning and Jianguo~Zhu%
\thanks{F.~Ning and J.~Zhu are with the School of Electrical and Computer Engineering, The University of Sydney, Sydney, Australia (e-mail: fnin0084@uni.sydney.edu.au; jianguo.zhu@sydney.edu.au). (Corresponding author: Jianguo~Zhu.)}}
\maketitle

\begin{abstract}
A battery in Australia's National Electricity Market ramps linearly to a new power target every 5~min and is settled on the energy under the ramp, so half of each target's energy settles at the next interval's price. Step valuation treats each target as constant power over its interval and prices this energy at the current price; dynamic programming needs the present power as a second state variable to price it correctly. This paper proposes the inventory-position reduction, which replaces both state variables by the stored energy left after a hypothetical linear ramp to zero and prices each target at a weighted mean of its own price and the next expected price. The reduction is exact when no feasible ramp crosses zero and the feasible targets depend on power only through this position. Otherwise, on a fixed price path, a linear program plus a dual-based reversal premium bounds the physical optimum. Closed-form switching prices show how the next price shifts the offer threshold between targets. In a 1004-day simulation, the reduction earns 7.0\% more profit than step valuation in the four mainland regions and is noninferior to two-dimensional dynamic programming with a median of 81\% less computing time.
\end{abstract}


\section{Introduction}
\IEEEPARstart{I}{n} the Australian National Electricity Market (NEM), a battery receives an end-of-interval power target every 5~min and moves to it along a linear ramp from its present output~\cite{aemoDispatchProcedure}. Settlement uses metered energy~\cite{aemcNerSpotTransactions}, which along the ramp is the trapezoid between consecutive targets. Half of each target's energy thus settles in the next interval, and a ramp that crosses zero splits into a discharge triangle and a charge triangle with different efficiencies. Offer prices for up to ten bands per direction are locked at 12:30 Australian Eastern Standard Time (AEST) on the previous day~\cite{aemoSpotTimetable2026}, and rebids can then change the quantity in each band but not its price. The value of an offer therefore depends jointly on the stored energy and the present power.

Step valuation treats each target as constant power over its own interval, so the half of the target's energy that settles at the next price is valued at the current price. Dynamic programming (DP) over stored energy and present power, called 2-D DP below, values this carried energy correctly. Its value function, however, depends on power as well as on stored energy, so the threshold and opportunity-cost offers derived for single-state storage models do not apply to it directly. Its cost also grows with the square of the number of power levels.

Ramps already enter state-of-charge (SoC) accounting in market designs. The 2019 proposal of the California Independent System Operator (CAISO) uses the mean of the two most recent dispatch instructions under a linear ramp~\cite{caisoEsder4}, a Lawrence Berkeley National Laboratory report integrates adjacent charge and discharge schedules in separate trapezoids~\cite{moreira2024}, and a recent clearing model weights the previous and current targets in its SoC update but excludes within-interval reversals~\cite{baldick2026tech}. Endpoint-averaged energy and power trajectories also appear in expansion planning~\cite{tejada2020}, in unit commitment, energy and reserve clearing, and self-scheduling~\cite{morales2013,morales2014ramp,morales2015}, in continuous-time scheduling~\cite{khatami2018,zhang2025trajectories}, and in a power-based market that prices each endpoint through its power-balance dual~\cite{philipsen2019}. The inventory-position reduction (IPR) proposed in this paper instead values the settled energy of a battery's ramps for offers on locked price bands, with separate charge and discharge triangles at zero crossings, directional marginal loss factors (MLFs), and the energy needed for a ramp to zero.

Storage bidding methods value stored energy through a continuation function, approximated analytically under a Markov price model~\cite{zheng2022}, on graphics processing units~\cite{leeSun2026}, and by monotone approximate DP~\cite{jiang2015}, or optimize bids over price scenarios~\cite{krishnamurthy2018}. Information-relaxation duals, decomposition gaps, and bounded real-time DP certify or guide such computations~\cite{lohndorf2023,scenarioSpatial,mcmahan2005}. Recent formulations refine the storage model itself for self-scheduling, bidding, and clearing~\cite{teng2026,wang2026bidding,ren2025,baldick2026,tightStorageMip,socReserveCoopt}.

The closest physical precedent is the storage model of Finnah et al.~\cite{finnah2022} for day-ahead and intraday markets, solved by approximate DP with stored energy and present power in the state. In their model, the day-ahead auction pays scheduled hourly volumes and the intraday auction quarter-hour volumes, and the energy that a linear transition shifts into the next quarter-hour is priced as a deviation. The NEM study of Prakash et al.~\cite{prakash2025} computes interval energy as dispatch power times interval duration. Under step settlement, the optimal trading policy of a capacity-limited storage asset is a pair of price-dependent basestock targets~\cite{secomandi2010}, and SoC-segment bids follow from the marginal opportunity value of stored energy, the efficiencies, and the operating costs~\cite{zheng2023soc}. The name follows inventory theory, where the inventory position, stock on hand plus stock on order, reduces Bellman's delayed-delivery model to a sequence of one-variable DP functions~\cite{bellman1961}. For ramps that do not cross zero, it is a linear change of state of the kind used in ramp-invariant (triangle-hold) discretization~\cite{franklin1998} and in the reduction of linear systems with delayed controls to delay-free ones~\cite{artstein1982}. Ramps across zero break this linearity.

NEM offers can use the operator's 5-min pre-dispatch (P5MIN) and half-hourly pre-dispatch (PD) price projections. For NEM batteries, empirical pre-dispatch error quantiles give asymmetric charging and discharging price adjustments~\cite{imannezhad2027}, and forecast-informed trading has been backtested against a threshold rule with pre-dispatch prices~\cite{fabre2025}. Decision-aware methods calibrate a price uncertainty set through the sensitivity of a robust dispatch~\cite{zhu2025} or scale SoC margins by a split-conformal quantile~\cite{lee2026conformal}. Online calibration methods adjust a parameter from observed feedback: adaptive conformal inference updates a miscoverage level~\cite{gibbs2021}, rolling risk control updates a parameter by the observed loss minus its target~\cite{rollingRc2023}, and conformal decision theory applies an additive update to a decision parameter~\cite{lekeufack2024}. For storage, an online arbitrage controller calibrates opportunity-value prediction intervals using temporal-difference errors~\cite{wu2026}. IPR applies this additive update to its forecast trust, with the realized shortfall of the submitted offer against the zero-trust offer as the loss, and bounds the average loss under delayed feedback.

Existing participant models thus either keep power as a second state variable~\cite{finnah2022} or assume constant power within each interval~\cite{prakash2025}; single-state bidding methods assume step settlement~\cite{zheng2022,zheng2023soc}; and clearing-side SoC models exclude within-interval reversals~\cite{baldick2026tech}. This paper prices the carried energy with a single state variable, the inventory position, and characterizes when this reduction is exact and what it can lose otherwise. The contributions are as follows:
\begin{enumerate}
\item We reduce the dispatch recursion for battery offers under linear-ramp settlement to the inventory position, with an energy-feasibility test for stopping and corrections for zero crossings, and give sufficient conditions and a converse for exactness.
\item We bound the physical optimum on a fixed price path by a linear program plus a dual reversal premium and derive closed-form switching prices between same-side targets.
\item We bound the average clipped shortfall of an online forecast-trust rule against zero trust under delayed feedback.
\item We evaluate IPR on 1004 held-out days, on which it earns 7.0\% more than step valuation in four mainland NEM regions and is noninferior to 2-D DP with a median of 81\% less CPU time over five regions.
\end{enumerate}

\section{Market Setting and Problem}\label{sec:market}

\subsection{Dispatch, Ramps, and Settlement}\label{sec:dispatch}
\begin{figure}[!t]
\centering
\includegraphics[width=\columnwidth]{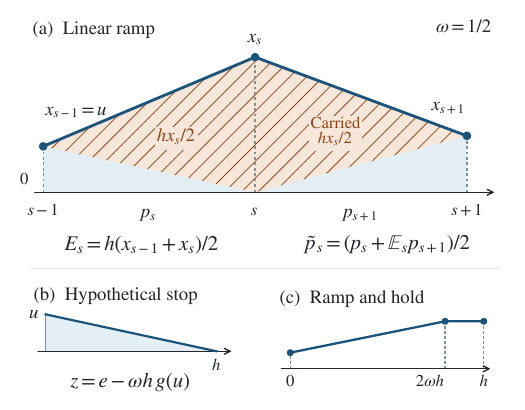}%
\caption{(a) Linear ramp between consecutive targets and trapezoid settlement. Hatched areas show the energy of target $x_s$, and light areas that of the adjacent targets. (b) Inventory position $z$ after a hypothetical stop. (c) Ramp followed by a hold ($\omega=0.4$).}
\label{fig:ramp}
\end{figure}

Let $h=1/12$ be the interval length in hours. In interval $s$ the battery receives a signed target $x_s\in[-P,P]$~MW, positive for discharge, and ramps linearly from $x_{s-1}$. We let the ramp occupy the first $2\omega h$ of the interval and hold the target for the rest, with $0<\omega\le1/2$; the NEM default of a ramp across the whole interval~\cite{aemoDispatchProcedure} is $\omega=1/2$ (Fig.~\ref{fig:ramp}). With $x^+=\max(x,0)$ and $x^-=\max(-x,0)$, a same-side interval delivers $h[\omega x_{s-1}+(1-\omega)x_s]$~MWh, so a fraction $\omega$ of each target's energy settles in the following interval. On a strict reversal between magnitudes $a,b>0$, the initial direction delivers $\omega ha^2/(a+b)$ and the final direction $\omega hb^2/(a+b)+(1-2\omega)hb$.

We value discharge energy at $m_+p_s$ and charge energy at $m_-p_s$, where $p_s$ is the regional price and $m_+,m_->0$ are the generation and load marginal loss factors (MLFs), and charge a throughput fee $c$ per MWh in both directions. The operator settles the net energy of each interval at one of the two factors, chosen by the sign of total net flow at the transmission node~\cite{aemoSettlementFactSheet}. For a battery whose own flow sets that sign, the two valuations differ only in intervals whose ramp crosses zero (Section~\ref{sec:identities}). A constant power $x$ at price $p$ earns cash at the rate
\begin{equation}
\phi_p(x)=p\,(m_+x^+-m_-x^-)-c\,|x|.\label{eq:phi}
\end{equation}
Stored energy $e\in[0,\Emax]$ falls at the rate $g(x)=A_dx^+-A_cx^-$, with $A_d=1/\eta_d$, $A_c=\eta_c$, and directional efficiencies $\eta_c,\eta_d\in(0,1]$. Write $\gamma=A_d-A_c\ge0$ and $\kappa(p)=(m_--m_+)p+2c$.

\subsection{Offers and Forecasts}
The battery offers generation and load in up to ten price bands per direction~\cite{aemoBduBidValidation}. Band prices for each trading day, which runs from 04:00 to 04:00 AEST, are locked at 12:30 AEST on the previous day. In our simulation, each rebid reallocates the quantities among the bands. A generation band clears in full when the price is at least its band price divided by $m_+$, and a load band clears when the price is at most its band price divided by $m_-$. Before June 3, 2024, the generation and load offers of a battery were dispatched as one signed target. Since that date, the start of the operator's transition to bidirectional units~\cite{aemoBduCutover}, the battery has been bid as one such unit. Its highest active load price divided by $m_-$ must then lie strictly below its lowest active generation price divided by $m_+$~\cite{aemoBduBidValidation}.

P5MIN is published every 5~min for 12 intervals at leads of 0 to 55~min, and PD every half-hour up to the end of the last trading day with locked prices, 16 to 39.5~h ahead~\cite{aemoPredispatchProcedure,aemoSpotTimetable2026}. A projection is usable at a decision only if its publication time precedes both the decision and the start of the interval it forecasts. Final regional reference prices (RRPs) are treated as published 5~min after their interval ends.

\subsection{Problem and Reference Valuations}
\begin{figure}[!t]
\centering
\includegraphics[width=\columnwidth]{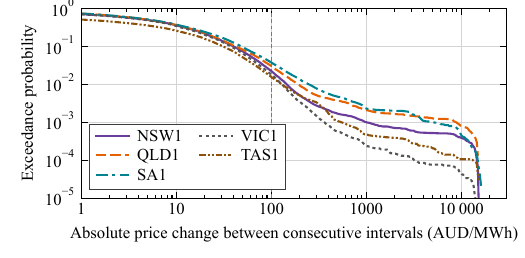}%
\caption{Exceedance probability of the absolute change in regional price between consecutive 5-min intervals, October 2021 to December 2023. The dashed line marks 100~AUD/MWh.}
\label{fig:dprice}
\end{figure}

At each interval the battery submits a feasible allocation of power to the locked bands, and the realized price selects the cleared target $x_s$. The battery offers energy only, is a price taker, and follows its targets exactly. The objective is the expected profit over the intervals $s=1,\dots,T$ of the day: settlement cash less fees plus a terminal value $\nu$ per MWh of energy stored at the end of the day. Let $\mathcal F_s$ be the information available when the target is cleared, which includes $p_s$, and $\Ex_s$ the expectation given $\mathcal F_s$. The state at that time is $(e,u)$ with $u=x_{s-1}$. With the target chosen after $p_s$ is observed, the dispatch value satisfies
\begin{equation}
V_s(e,u)=\max_{x}\bigl\{K_s(u,x)+\Ex_sV_{s+1}(e'(e,u,x),x)\bigr\}\label{eq:dispatch}
\end{equation}
with $V_{T+1}(e,x)=\nu e$. Here $K_s(u,x)$ and $e'(e,u,x)$ are the exact cash and stored energy after the ramp from $u$ to $x$, and the maximum runs over targets whose ramp and stop reserve respect the power and energy limits. On grids of stored energy and power, 2-D DP evaluates \eqref{eq:dispatch}. Step valuation replaces $K_s(u,x)$ by $h\phi_{p_s}(x)$ and the energy change by $hg(x)$, so its state is $e$ alone. For the full ramp with unit efficiencies, no fee, a common MLF $m$, fixed boundary targets, and an affine terminal value, the ramp and step values of a path differ by a constant plus $(hm/2)\sum_{t<T}(p_{t+1}-p_t)x_t$. Choosing the step optimum over a common feasible path set therefore loses at most $(hm/2)\sum_{t<T}w_t|p_{t+1}-p_t|$ of ramp value, where $w_t$ is the width of the feasible power range at endpoint $t$. From October 2021, when 5-min settlement began, to December 2023, changes above 100~AUD/MWh occurred in 1.5\% to 3.7\% of NEM intervals, depending on the region (Fig.~\ref{fig:dprice}), but made up 27\% to 66\% of the sum of $|p_{t+1}-p_t|$.

The offer is fixed before $p_s$ is known, as one allocation $A$ that clears the target $x_s=A(p_s)$, and \eqref{eq:dispatch} gives the value of each cleared target. Each controller values later intervals with its own model on the deterministic continuation path of Section~\ref{sec:law}, where each price is known when its target is chosen. In the current interval, it selects the feasible allocation of highest expected value under the price distribution (Section~\ref{sec:alloc}).

\section{Price Distribution and Forecast Path}\label{sec:law}
The allocation uses a predictive distribution of the current regional price conditional on the issued projection. We fit it by isotonic distributional regression (IDR)~\cite{henzi2021}, which constrains the fitted price distributions to be stochastically nondecreasing in the projection. IDR turns single-valued forecasts into calibrated predictive distributions without parametric assumptions~\cite{henzi2021,easyuq2024} and has been applied to day-ahead electricity prices~\cite{lipiecki2024} and to the P5MIN and PD projections of the NEM~\cite{ning2026calibrating}. A distribution is fitted for each region, product, and lead (six lead groups for PD) on the preceding 90 days of published prices and refitted at the start of each month. The allocation of Section~\ref{sec:alloc} needs only the probability and the first moment of the price in each band cell, and both follow from the fitted distribution.

The continuation uses a deterministic path built from the latest issued projections. For each pair of origin and target half-hours, the ratio $(Y+50)/(\hat Y+50)$ of final price $Y$ to issued projection $\hat Y$, clipped to $[0.3,3]$, is averaged over the preceding 28 days. An issued value $\hat Y$ then enters the path $\hat p$ as $(\hat Y+50)\xi-50$, where $\xi$ is the mean ratio of its pair.

\section{Inventory-Position Reduction}\label{sec:ipr}

\subsection{Inventory Position and Path Identities}\label{sec:identities}
\begin{definition}
The inventory position of stored energy $e$ at present power $u$ is $z=e-\omega h\,g(u)$, the stored energy left after a hypothetical ramp-and-hold stop from $u$ to zero.
\end{definition}

For consecutive targets $u,x$ let $k(u,x)=|ux|/[2(|u|+|x|)]$ if $ux<0$ and $k(u,x)=0$ otherwise, and let $d(u,x)=2\omega h\,k(u,x)$. For $|u|,|x|\le P$, $k\le P/4$ and $d\le\omega hP/2$. Write $d_s=d(x_{s-1},x_s)$.

\begin{proposition}[Path identities]\label{prop:path}
For an interval with one price $p_s$, the inventory position and the net cash $K_s$ satisfy
\begin{align}
z_s&=z_{s-1}-h\,g(x_s)+\gamma d_s,\label{eq:zbal}\\
K_s&=h[\omega\phi_{p_s}(x_{s-1})+(1-\omega)\phi_{p_s}(x_s)]+\kappa(p_s)d_s.\label{eq:cash}
\end{align}
Given the power limits and a feasible initial state, the stored energy along every ramp and the stop reserve at every interval end lie in $[0,\Emax]$ if and only if every $z_s$ does.
\end{proposition}

\begin{figure}[!t]
\centering
\includegraphics[width=\columnwidth]{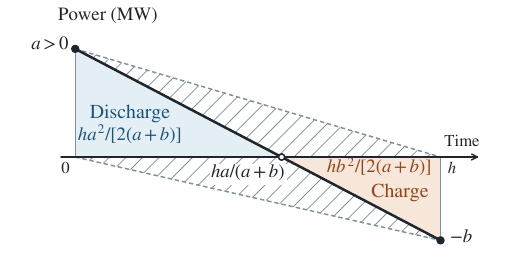}%
\caption{Reversal from $a$ to $-b$ at $\omega=1/2$. Endpoint weighting overcounts the energy of each direction by a hatched area $hk=d$.}
\label{fig:reversal}
\end{figure}

On a reversal, the endpoint-weighted energy of each direction exceeds its delivered energy by $d_s$ (Fig.~\ref{fig:reversal}). The corrections $\gamma d_s$ and $\kappa(p_s)d_s$ vanish on same-side transitions, including those that start or end at zero. Under the operator's net settlement, the cash correction becomes $(m_--m_+)p_s\min\{E^+_s,E^-_s\}+2cd_s$, where $E^+_s$ and $E^-_s$ are the endpoint-weighted discharge and charge energies. It also vanishes on same-side transitions, and Theorems~\ref{thm:exact} and~\ref{thm:bounds}(a) hold with it in place of $\kappa(p_s)d_s$.

\subsection{Exact Reduction}
\begin{theorem}[Exact reduction]\label{thm:exact}
Let prices be exogenous and value cash by conditional expectation. Suppose the corrections in \eqref{eq:zbal}--\eqref{eq:cash} vanish on every available transition and the set of feasible targets depends only on $z$ and $\mathcal F_s$. For $s<T$ let $\tilde p_s=(1-\omega)p_s+\omega\Ex_sp_{s+1}$ and $F_s(x)=h\phi_{\tilde p_s}(x)$, and let $F_T(x)=(1-\omega)h\phi_{p_T}(x)+\nu\omega h\,g(x)$ and $W_{T+1}(z)=\nu z$. Then $V_s(e,u)=\omega h\phi_{p_s}(u)+W_s(z)$, where
\begin{equation}
W_s(z)=\max_{x\in\mathcal X_s(z)}\bigl\{F_s(x)+\Ex_s W_{s+1}(z-hg(x))\bigr\},\label{eq:reduced}
\end{equation}
and $\mathcal X_s(z)$ is the subset of $\mathcal X_s$, the set of targets within the power limits, with $z-hg(x)\in[0,\Emax]$.
\end{theorem}

The theorem applies to the dispatch recursion \eqref{eq:dispatch}, which each controller also uses for later intervals on the continuation path. Recursion \eqref{eq:reduced} is a step-energy recursion in $z$ in which each endpoint is priced at a weighted mean of its own price and the next expected price. An exact step solver applied to the transformed stored energy, prices, target sets, and terminal value therefore returns the physical value and an optimal policy. On the 10-MW grid with a round-trip efficiency of 85\%, charge and discharge moves are integer multiples of a common energy unit. Every successor then lies on the lattice through the initial position, and \eqref{eq:reduced} is solved there without interpolation.

Both corrections vanish for every transition and price if and only if no admissible transition is a strict reversal, or $\eta_c=\eta_d=1$, $c=0$, and $m_+=m_-$. If targets can be chosen independently in $[-P,P]$, the same conditions are necessary for the value to separate, at every price, into a term in the initial power and a term in $z$, already at the last interval (Appendix).

\subsection{Switching Prices Between Targets}\label{sec:switch}
For a trial price $p$ in the current interval, the carried energy is valued at $q_\rho=(1-\rho)p+\rho\hat q$, where $\hat q=\hat p_{s+1}$ is the next price of the continuation path and $\rho\in[0,1]$ is the trust in it (Section~\ref{sec:trust}). The continuation is held fixed across trial prices.

\begin{proposition}[Switching prices]\label{prop:switch}
Fix the initial state of a nonterminal interval and targets $x_1<x_2$ on side $\sigma\in\{+1,-1\}$ whose ramps do not cross zero. Let $\Delta x=x_2-x_1$, $z_i=z-hg(x_i)$, $\Delta W=W_{s+1}(z_2)-W_{s+1}(z_1)$, and
\begin{equation}
\theta=\frac{\sigma c}{m_\sigma}-\frac{\Delta W}{hm_\sigma\Delta x}.\label{eq:theta}
\end{equation}
The larger target gains $hm_\sigma\Delta x[(1-\omega)p+\omega q_\rho-\theta]$ over the smaller, so it is preferred above
\begin{equation}
r=\frac{\theta-\omega\rho\hat q}{1-\omega\rho},\label{eq:switch}
\end{equation}
which equals $(2\theta-\rho\hat q)/(2-\rho)$ at $\omega=1/2$. For any initial power, and for targets on either side valued with the exact triangles, each target's value is affine in $p$, $S_xp+I_x$, with $S_x$ strictly increasing in $x$. Cleared targets are therefore nondecreasing in price, and the switching prices are the breakpoints of the upper envelope of these lines.
\end{proposition}

Thus \eqref{eq:switch} adjusts the step indifference price $\theta$ of a same-side pair for the trust-weighted next price of the carried energy. At full trust and $\omega=1/2$, $r=2\theta-\hat q$, so a next price above $\theta$ lowers the switching price below $\theta$. A target across zero leads to the physical successor $z-hg(x)+\gamma d(u,x)$. Its value is the cash of the two triangles of Section~\ref{sec:dispatch} at $p$, plus the value $\omega h\phi_{q_\rho}(x)$ of the carried energy and $W_{s+1}$ at this successor, and is again affine in $p$. For initial power $a>0$ and target $-b$ with $b\ge0$,
\begin{align}
S_{-b}&=h\bigl[\omega(m_+a^2-m_-b^2)/(a+b)-(1-\omega-\omega\rho)m_-b\bigr],\nonumber\\
I_{-b}&=-h\bigl[c\bigl(\omega(a^2+b^2)/(a+b)+(1-\omega)b\bigr)+\omega\rho m_-\hat q\,b\bigr]\nonumber\\
&\quad+W_{s+1}\bigl(z+hA_cb+\gamma d(a,-b)\bigr),\label{eq:reverse}
\end{align}
and for initial power $-a$ the two triangles exchange directions. Targets $x<x'$ switch at $(I_x-I_{x'})/(S_{x'}-S_x)$ when both lines attain the upper envelope there. If $W_{s+1}$ is affine over the reachable positions, all pairs on one side whose ramps do not cross zero share one threshold $\theta_\sigma$.

\subsection{Reversal Bounds and Certificates}\label{sec:bounds}
Fix an issued price suffix from interval $t$ to $T$, with initial target $x_{t-1}=u$, and hold prices fixed during the rollout. Let $U_t$ be the physical optimum and $W_t$ the reduced optimum, and let $J_t$ be the value of the rollout that, from previous target $y$ and position $z$, takes the feasible target $x$ that maximizes $F_s(x)+\kappa(p_s)d(y,x)+W_{s+1}(z-hg(x)+\gamma d(y,x))$ and repeats. All three exclude the common term $\omega h\phi_{p_t}(u)$ of the initial target, and $F_s$ uses the issued prices. Let $\WLP_t$ be the optimum of the split linear program (LP) that relaxes \eqref{eq:reduced}. The LP replaces each target by discharge and charge powers $D^{\mathrm{split}}_s,Q^{\mathrm{split}}_s\in[0,P]$ with energy draw $A_dD^{\mathrm{split}}_s-A_cQ^{\mathrm{split}}_s$ and positions in $[0,\Emax]$, expands $F_s$ linearly in them, and drops the coupling of power between intervals. Its balance duals are $\lambda_s$, with $\lambda_{T+1}=\nu$. Define $\pi_s(x)=F_s(x)-\lambda_shg(x)$, the stage loss $L_s(x)=\max_{x'\in\mathcal X_s}\pi_s(x')-\pi_s(x)$ on $\mathcal X_s$, $\Gamma_s=\kappa(p_s)+\gamma\lambda_s$, and, with $B_{T+1}=0$,
\begin{equation}
B_s(y)=\max_{x\in\mathcal X_s}\{-L_s(x)+\Gamma_s\,d(y,x)+B_{s+1}(x)\}.\label{eq:premium}
\end{equation}

\begin{theorem}[Reversal bounds]\label{thm:bounds}
(a) For any signs of prices and $\nu$, $U_t\le\WLP_t+B_t(u)$.

(b) Let the targets of every interval range independently over $[-P,P]$, let $\nu\ge0$, and let $\kappa(p_s)\ge0$ and $m_-p^*_s+c\ge\max\{0,\eta_c\eta_d(m_+p^*_s-c)\}$ at every $s\ge t$, where $p^*_s=\tilde p_s$ for $s<T$ and $p^*_T=p_T$. Then $W_t\le J_t\le U_t\le W_t+B_t(u)$.

(c) With $L_{t-1}(u)=0$, let $\psi_s(y,x)=\Gamma_sd(y,x)-\tfrac12L_{s-1}(y)-\tfrac12L_s(x)$, $\beta_s=\max_{y,x}\psi_s(y,x)^+$, and $\overline{\mathcal R}=\{s\ge t:\beta_s>0\}$. Then $B_t(u)\le\sum_{s\ge t}\beta_s\le(\omega hP/2)\sum_{s\in\overline{\mathcal R}}\Gamma_s^+$. Under (b), an empty $\overline{\mathcal R}$ or $B_t(u)=0$ certifies $W_t=J_t=U_t$.
\end{theorem}

The inequality $m_-p^*_s+c\ge\eta_c\eta_d(m_+p^*_s-c)$ in (b) makes the split LP exact for the reduced problem. Sufficient conditions of this kind for exact storage relaxations in economic dispatch were given by Li et al.~\cite{li2016exact}, and this LP-equality condition follows Liu et al.~\cite{liu2026exact}.
The premium $B_t(u)$ bounds what the reduced continuation can miss through reversals along the suffix and needs one LP and one recursion over power levels. Let $B_t(u;\nu)$ be the premium computed with $\lambda_s\equiv\nu$. When the target sets do not depend on the previous target and the energy limits $[0,\Emax]$ are dropped, the two optima differ by exactly $B_t(u;\nu)$, so the bound is attained, $U_t=W_t+B_t(u;\nu)$, whenever a maximizer of each problem without these limits satisfies them. Section~\ref{sec:conditions} reports $B_t(u)$ for the submitted offers.

\subsection{Online Forecast Trust}\label{sec:trust}
For scored decision $j$, let $x_\rho$ be the cleared target at trust $\rho$ and $x_0$ that at zero trust, at the same state and price. Let $Q_j(x)$ be the realized value per MW of intervals $s$ and $s+1$ when the target of $s$ is $x$ and the targets before and after it are the realized $u$ and $x_{s+1}$. This value is the exact ramp cash at $p_s$ and $p_{s+1}$ less fees, plus $\nu$ times the change in stored energy. The loss
\begin{equation}
\ell_j=\min\{1,(Q_j(x_0)-Q_j(x_\rho))^+/C_\ell\},\label{eq:loss}
\end{equation}
with scale $C_\ell>0$, is zero at zero trust. A trust state $S^{\mathrm{tr}}$ starts at $\rho_1\in[0,1]$, offers use $\rho=\min\{1,\max\{0,S^{\mathrm{tr}}\}\}$, and each arriving loss updates
\begin{equation}
S^{\mathrm{tr}}\leftarrow\min\{1,S^{\mathrm{tr}}+\alpha(\varepsilon-\ell_j)\},\label{eq:update}
\end{equation}
with step $\alpha>0$ and target $\varepsilon\in[0,1]$. This is the additive update of conformal decision theory~\cite{lekeufack2024}, applied to a clipped profit shortfall against the zero-trust target.

\begin{theorem}[Delayed feedback]\label{thm:trust}
If every loss lies in $[0,1]$ and is zero at zero trust, and the losses are applied in order with loss $j$ applied before decision $j+d_{\mathrm{fb}}$, then for every price and forecast sequence and every $N\ge1$,
\begin{equation}
\frac1N\sum_{j=1}^N\ell_j\le\varepsilon+\frac{\rho_1+d_{\mathrm{fb}}\alpha(1-\varepsilon)}{\alpha N}.\label{eq:trustbound}
\end{equation}
\end{theorem}

\subsection{Allocation Across Locked Price Bands}\label{sec:alloc}
Band prices divided by the MLFs partition the price axis into cells $\mathcal I_n$, $n=1,\dots,N_{\mathrm{cell}}$, on which the cleared target is constant. With each target valued as $S_xp+I_x$ (Proposition~\ref{prop:switch}), an allocation $A$ that clears $A_n$~MW in cell $n$ has expected value
\begin{equation}
V(A)=\sum_n\bigl[S_{A_n}\Ex(p\,\mathbf 1\{p\in\mathcal I_n\})+I_{A_n}\Pr(p\in\mathcal I_n)\bigr]\label{eq:alloc}
\end{equation}
under the IDR distribution. A prefix DP over the cells maximizes \eqref{eq:alloc} over feasible allocations. Its state is the generation and load quantities cleared in the current cell on the 10-MW grid, and moving to a higher cell can only raise generation or lower load. From June 3, 2024, the single-unit price order reduces this state to the signed net quantity. Every state must give a feasible target within the band and capacity limits, and the differences between consecutive cells give the band quantities.

\subsection{Algorithm and Complexity}
\begin{figure}[!t]
\centering
\includegraphics[width=\columnwidth]{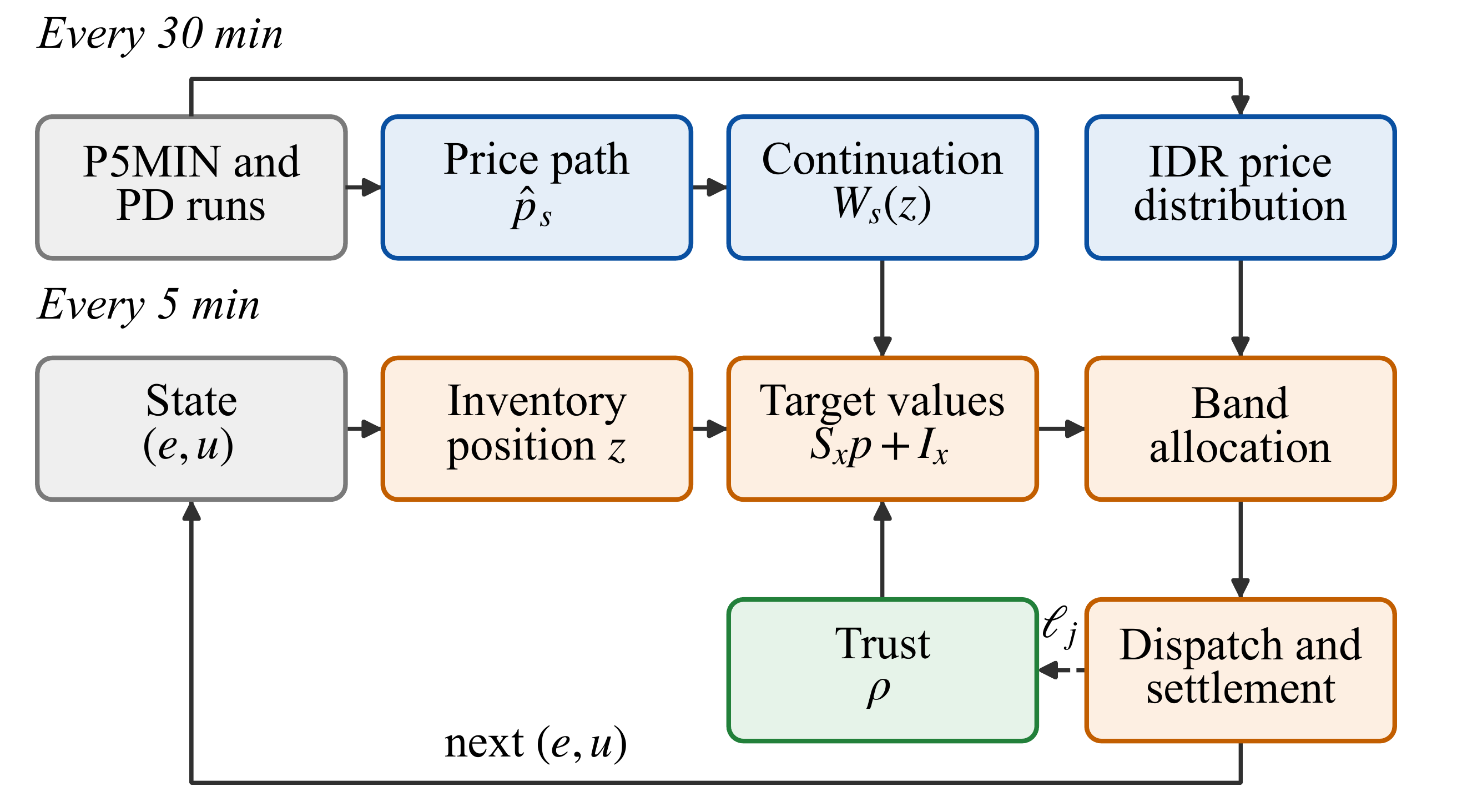}%
\caption{One IPR offer cycle. The path, the continuation, and the IDR distribution (refitted monthly) are evaluated at each half-hour refresh. Each 5-min offer values targets from $z$ and $u$, and delayed losses $\ell_j$ update the trust.}
\label{fig:cycle}
\end{figure}

Fig.~\ref{fig:cycle} and Algorithm~\ref{alg:ipr} give one half-hour cycle. Each first-interval target is scored as in Section~\ref{sec:switch}, with $W_{s+1}$ at its physical successor, and a reversal can move this successor off the lattice of the initial position. Because stage values depend only on moves and the terminal value is linear, $W_{s+1}(z)-\nu z$ depends on $z$ only through its index on the lattice through $z$ and the number of lattice points in $[0,\Emax]$. This number takes one of two values, so two tables give $W_{s+1}$ exactly at every successor. The comparison target $x_0$ in \eqref{eq:loss} comes from a second allocation at zero trust.

\begin{algorithm}[!t]
\caption{IPR Offer Cycle at a Half-Hour Refresh}\label{alg:ipr}
\small
\begin{algorithmic}[1]
\Require state $(e,u)$, trust state $S^{\mathrm{tr}}$, band prices, latest P5MIN and PD runs, IDR distributions
\LongState{Build the path $\hat p_s$ (Section~\ref{sec:law}) and $\tilde p_s=(1-\omega)\hat p_s+\omega\hat p_{s+1}$ for $s<T$; compute $W_s$ by \eqref{eq:reduced} as two tables}
\For{each of the six 5-min offers}
\State $z\gets e-\omega hg(u)$; $\rho\gets\min\{1,\max\{0,S^{\mathrm{tr}}\}\}$
\State Value each target $x$ on the 10-MW grid as $S_xp+I_x$
\State Allocate by the prefix DP for \eqref{eq:alloc}, and with $\rho=0$ for \eqref{eq:loss}
\State Submit; clear at the realized price; deliver; update $(e,u)$
\State Update $S^{\mathrm{tr}}$ by \eqref{eq:update} with each loss that has arrived
\EndFor
\end{algorithmic}
\end{algorithm}

Recursion \eqref{eq:reduced} costs $O(TN_z\NMW)$ per refresh on $N_z$ positions of $z$ and $\NMW$ targets per interval. On the lattice, $N_z$ grows in proportion to the number of power levels; on a fixed stored-energy grid with linear interpolation, it stays fixed. 2-D DP on $N_e$ stored-energy points costs $O(TN_e\NMW^2)$, because each of its $N_e\NMW$ states compares $\NMW$ targets. Scoring an offer costs $O(\NMW)$, the allocation $O(N_{\mathrm{cell}}\NMW^2)$, and the premium \eqref{eq:premium} $O(T\NMW^2)$ after its LP.

\section{Evaluation Design}\label{sec:design}

\begin{table*}[!t]
\caption{Held-Out Profit Differences, January 2024 to September 2026 (AUD/(MW$\cdot$day), Means With 95\% Intervals; Year Rows Pool the Mainland Regions)}
\label{tab:heldout}
\centering
\footnotesize
\setlength{\tabcolsep}{3pt}
\begin{tabular}{@{}lrrccccc@{}}
\toprule
Group & Region-days & Step mean & 2-D DP \ensuremath{-} step & IPR \ensuremath{-} step & IPR \ensuremath{-} 2-D DP & Reflection \ensuremath{-} step & IPR \ensuremath{-} reflection \\
\midrule
Mainland & 4016 & 392.42 & 25.74 [15.05, 38.17] & 27.57 [16.90, 40.17] & 1.83 [\ensuremath{-}0.18, 3.81] & 22.02 [11.62, 33.32] & 5.55 [1.98, 9.55] \\
NSW1 & 1004 & 482.56 & 23.97 [8.60, 38.86] & 26.47 [13.37, 40.50] & 2.50 [\ensuremath{-}3.30, 8.04] & 25.19 [13.09, 38.23] & 1.28 [\ensuremath{-}3.74, 6.00] \\
QLD1 & 1004 & 384.97 & 29.92 [18.99, 45.74] & 30.22 [19.72, 46.64] & 0.31 [\ensuremath{-}2.53, 2.67] & 29.89 [18.07, 46.94] & 0.33 [\ensuremath{-}4.63, 3.77] \\
SA1 & 1004 & 435.71 & 25.89 [\ensuremath{-}4.65, 57.26] & 29.56 [\ensuremath{-}2.56, 63.33] & 3.67 [\ensuremath{-}1.23, 8.57] & 18.02 [\ensuremath{-}16.33, 53.05] & 11.54 [5.03, 19.14] \\
VIC1 & 1004 & 266.45 & 23.18 [15.90, 32.91] & 24.05 [15.91, 34.63] & 0.86 [\ensuremath{-}1.14, 2.38] & 15.00 [10.62, 19.92] & 9.05 [3.85, 16.33] \\
\midrule
TAS1 & 1004 & 165.88 & \ensuremath{-}3.29 [\ensuremath{-}24.80, 9.69] & \ensuremath{-}1.60 [\ensuremath{-}23.04, 11.37] & 1.69 [0.70, 2.85] & \ensuremath{-}4.89 [\ensuremath{-}30.11, 10.02] & 3.30 [\ensuremath{-}0.31, 8.11] \\
\midrule
2024 & 1464 & 588.76 & 20.05 [9.07, 30.93] & 23.87 [14.77, 33.58] & 3.81 [0.23, 7.83] & 20.73 [11.85, 30.74] & 3.14 [\ensuremath{-}3.27, 8.30] \\
2025 & 1460 & 390.68 & 41.86 [24.38, 67.05] & 42.54 [25.73, 67.66] & 0.68 [\ensuremath{-}1.66, 3.05] & 31.75 [17.75, 50.78] & 10.79 [3.77, 19.88] \\
2026 & 1092 & 131.53 & 11.82 [\ensuremath{-}14.37, 38.46] & 12.54 [\ensuremath{-}15.58, 42.53] & 0.72 [\ensuremath{-}3.66, 4.63] & 10.76 [\ensuremath{-}19.74, 41.94] & 1.78 [\ensuremath{-}1.25, 4.82] \\
\bottomrule
\end{tabular}
\end{table*}

\begin{figure}[!t]
\centering
\includegraphics[width=\columnwidth]{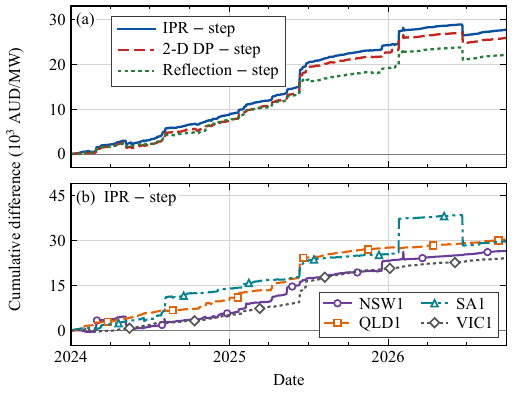}%
\caption{Cumulative difference in profit over the held-out period. (a) IPR, 2-D DP, and the reflection controller minus step, averaged over the mainland regions. (b) IPR minus step in each mainland region.}
\label{fig:cum}
\end{figure}

\subsection{Data and Periods}
We simulate a 100-MW, 200-MWh (2-h) battery in the five NEM regions, New South Wales (NSW1), Queensland (QLD1), South Australia (SA1), Tasmania (TAS1), and Victoria (VIC1), on the operator's P5MIN and PD runs and final RRPs, with the MLFs of representative sites at Wallgrove, Wandoan, Hornsdale, George Town, and Ballarat. The mainland MLFs range from 0.95 to 1.01 in both directions. The controllers were developed on NSW1 and SA1 from November 2021 to December 2023, split into tuning weeks (246 region-days) and development test weeks (238 region-days from January 12 to December 20, 2023). The held-out period covers every day from January 1, 2024, to September 30, 2026 (1004 days and 5020 region-days), and the single-unit rule applies on 850 of these days. Profit is pooled over the four mainland regions (4016 region-days). TAS1 is reported separately because its site, the regional reference node at George Town, is not a battery connection point.

\subsection{Battery and Controllers}
The battery has an 85\% round-trip efficiency split into equal directional efficiencies $\sqrt{0.85}$, a throughput fee of 5~AUD/MWh in each direction, and $\omega=1/2$. Targets lie on a 10-MW grid with no ramp-rate limit, and step valuation and 2-D DP use a stored-energy grid of 2400 intervals with linear interpolation between grid points. Each controller starts at 100~MWh and 0~MW and carries its own state across days. Forecasts and the continuation path refresh every 30~min over a horizon that ends at midnight AEST, when each region-day ends, and offers are formed every 5~min. The first 55 minutes use the latest usable P5MIN run, and later intervals use the latest usable PD run. All controllers use the same band prices on each trading day. In each direction, four bands are fixed anchors that include the market floor and cap. The other six are the 5th, 23rd, 41st, 59th, 77th, and 95th percentiles of the hindsight marginal value of stored energy over the preceding 90 days, converted to charge and discharge prices.

The four controllers share the continuation path, the band prices, the IDR distributions, the physical feasibility test of the first target, and the allocation of Section~\ref{sec:alloc}. Step values each target as constant power over its interval, evaluates its continuation at $e-hg(x)$ clamped to the grid, and uses unit MLFs in its recursion. 2-D DP runs over stored energy and power with trapezoid settlement, evaluates its continuation at the physical stored energy, and values the carried half-interval at the next price of the path, that is, at full trust. The reflection controller values the current interval as IPR does and, from the end of the carried half-interval onward, uses the step continuation at the stored energy left at that point. IPR and the reflection controller each learn their own trust by \eqref{eq:update} with $\alpha=0.05$, $\varepsilon=0.10$, $d_{\mathrm{fb}}=4$, $C_\ell=1$~AUD/MW, and $\rho_1=1$.

\subsection{Accounting and Inference}
Profit for a region-day is the settlement at final RRP with the directional MLFs of Section~\ref{sec:dispatch}, less the throughput fee, plus the terminal value times the change in stored energy. It is divided by the 100-MW rating and reported in AUD/(MW$\cdot$day). The terminal value $\nu$ is the mean final RRP over the seven complete days ending two days before delivery.

Controllers are compared by paired differences over region-days (Table~\ref{tab:heldout} and Fig.~\ref{fig:cum}), pooled with equal weights over the four mainland regions. The 95\% intervals are percentile intervals from 10\,000 draws of a moving-block bootstrap with 7-day blocks that keep the regions of each date together. IPR is noninferior to 2-D DP if the lower end of the interval of IPR $-$ 2-D DP exceeds $-3$~AUD/(MW$\cdot$day). Robustness is checked by replacing the mean with a Huber M-estimate of location, by deleting each calendar week across all regions, and by removing the ten region-days per region with the highest perfect-foresight profit.

\subsection{External Baseline}
The external baseline adapts the rolling mixed-integer linear program (MILP) of Prakash et al.~\cite{prakash2025} to offers. The MILP is a price-taking energy schedule over an undiscounted 6-h lookahead, chosen from 4, 6, 8, and 15~h on the tuning weeks. HiGHS re-solves it every 5~min on the issued price path to a 1\% relative gap. Its objective uses the directional MLFs and the common fee, and the common terminal value prices the stored energy at midnight whenever the lookahead reaches it. It offers through the common band prices and allocation, valuing each target $x$ that is feasible under the physical ramp at $h\phi_p(x)-\mu hg(x)$ for a trial price $p$. Here $\mu$ is the central difference of the optimal lookahead profit, solved to zero gap, over $\pm1$~MWh of initial stored energy, one-sided within 1~MWh of the energy limits.

\section{Results}\label{sec:results}

\subsection{Held-Out Comparisons}
In the mainland pool (Table~\ref{tab:heldout}), IPR earned 7.0\% more profit than step, and 2-D DP earned 6.6\% more, both with intervals above zero. IPR $-$ 2-D DP was 1.83~AUD/(MW$\cdot$day) [$-0.18$, 3.81], 0.44\% of the 2-D DP mean; the lower end lies above the margin of $-3$~AUD/(MW$\cdot$day) (0.7\% of the 2-D DP mean), so IPR is noninferior to 2-D DP. The reflection controller earned 5.6\% more than step, and IPR earned 1.3\% more than it (5.55~AUD/(MW$\cdot$day) [1.98, 9.55]). Within the reflection controller, online trust earned 3.8\% more than fixed zero trust and 0.3\% more than fixed full trust.

IPR $-$ step ranged from 5.5\% of the step mean in NSW1 to 9.0\% in VIC1 and was $-1.0$\% in TAS1. IPR $-$ 2-D DP was positive in each region and in each year, from 0.1\% of the 2-D DP mean in QLD1 to 1.0\% in TAS1. Under all three robustness checks, 2-D DP $-$ step, IPR $-$ step, and IPR $-$ 2-D DP stayed positive, with smallest values of 14.08, 15.70, and 1.45~AUD/(MW$\cdot$day). Fig.~\ref{fig:cum} shows that the gain of IPR over step rose over each calendar year in every mainland region, and the daily mainland difference was positive on 84\% of days. The largest steps in the curves fall on days with high perfect-foresight profit.

\begin{figure}[!t]
\centering
\includegraphics[width=\columnwidth]{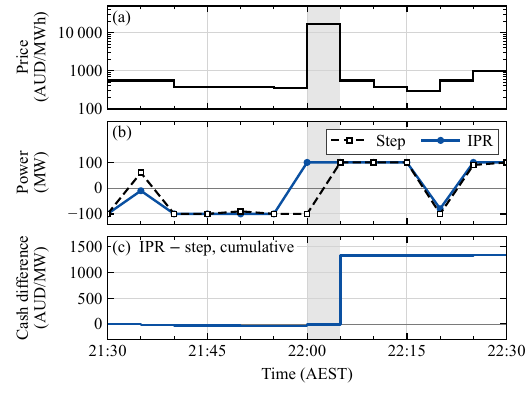}%
\caption{Step and IPR around the SA1 price spike of August 11, 2023 (shaded). (a) Price. (b) Power, positive for discharge. (c) Cumulative cash of IPR minus step.}
\label{fig:mech}
\end{figure}

\begin{figure}[!t]
\centering
\includegraphics[width=\columnwidth]{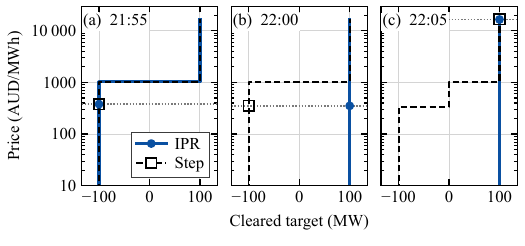}%
\caption{Offers of step and IPR for the intervals ending at (a) 21:55, (b) 22:00, and (c) 22:05 in Fig.~\ref{fig:mech}, as the cleared target at each price. The offers coincide in (a), and targets do not change below 10~AUD/MWh. Dotted lines mark the realized prices, and markers the cleared targets.}
\label{fig:offers}
\end{figure}

\subsection{Offers Around a Price Spike}
Fig.~\ref{fig:mech} shows the hour around an SA1 price of 16\,575~AUD/MWh in the development window with the largest gain. IPR began its reversal from $-100$ to $+100$~MW one interval before the spike and discharged at full power through it, delivering 8.33~MWh. Step began the reversal in the spike interval and crossed zero halfway through it, delivering 2.08~MWh in each direction. In the offers of Fig.~\ref{fig:offers}, the forecast path for the interval ending at 22:00 placed the spike in the next interval. Step offered to charge below 1033~AUD/MWh and was charging at the realized 352~AUD/MWh, whereas IPR offered full discharge at every price because half of the energy of this target settles in the spike interval.

\begin{figure}[!t]
\centering
\includegraphics[width=\columnwidth]{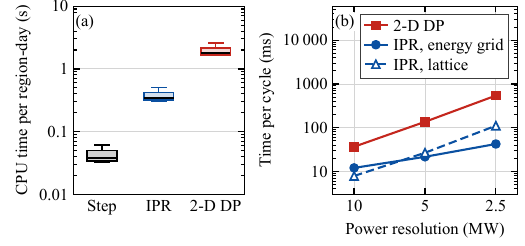}%
\caption{Computation time. (a) CPU time per held-out region-day; boxes span the quartiles and whiskers the 5th to 95th percentiles. (b) Median time per half-hour offer cycle in the timing trial.}
\label{fig:cpu}
\end{figure}

\subsection{Computation}
All times are single-thread CPU times on an Apple M2 laptop (8~GB of RAM, Python~3.12). In Fig.~\ref{fig:cpu}(a), IPR used a median of 0.341~s per held-out region-day and 2-D DP 1.779~s, and the median of their ratio on the same region-day was 0.190 (95th percentile 0.210). We also timed warm-started half-hour cycles of six offers in all five regions on December 7--9, 2023. Refining the power resolution from 10 to 2.5~MW (Fig.~\ref{fig:cpu}(b)) raised the median cycle time of 2-D DP from 36.7 to 542.5~ms but that of IPR on the same 2400-interval stored-energy grid only from 12.1 to 42.4~ms. On its lattice, which refines with the power resolution, IPR took about a fifth of the 2-D DP time at each resolution.

\begin{table}[!t]
\caption{Comparisons on the Development Test Weeks, NSW1 and SA1, 238 Region-Days (AUD/(MW$\cdot$day))}
\label{tab:development}
\centering
\footnotesize
\setlength{\tabcolsep}{4pt}
\begin{tabular}{@{}lrl@{}}
\toprule
Controller or contrast & Mean & 95\% interval \\
\midrule
Rolling MILP & 530.89 & [311.51, 819.65] \\
Step & 537.15 & [316.45, 826.14] \\
IPR & 556.84 & [333.31, 851.70] \\
\midrule
Step \ensuremath{-} rolling MILP & 6.26 & [2.60, 11.57] \\
2-D DP \ensuremath{-} step & 18.93 & [0.71, 36.88] \\
Reflection \ensuremath{-} step & 17.90 & [6.96, 29.47] \\
IPR \ensuremath{-} step & 19.70 & [4.90, 33.14] \\
\midrule
\multicolumn{3}{@{}l}{IPR minus:} \\
\quad Rolling MILP & 25.96 & [15.24, 36.89] \\
\quad 2-D DP & 0.77 & [\ensuremath{-}5.93, 5.40] \\
\quad 2-D DP, online trust & 1.33 & [0.16, 2.52] \\
\quad 2-D DP, 4800-interval grid & 0.50 & [\ensuremath{-}7.70, 6.08] \\
\quad IPR, zero trust & 10.13 & [\ensuremath{-}0.31, 19.27] \\
\quad IPR, full trust & \ensuremath{-}1.01 & [\ensuremath{-}8.83, 3.95] \\
\quad IPR, step prices in continuation & \ensuremath{-}1.64 & [\ensuremath{-}10.86, 4.34] \\
\quad IPR, 2400-interval grid & 0.46 & [\ensuremath{-}1.64, 2.75] \\
\bottomrule
\end{tabular}
\end{table}

\subsection{Development Comparisons}
On the 238 development test region-days (Table~\ref{tab:development}), IPR earned 4.9\% more than the adapted MILP, which, like step, treats each target as constant power over its interval. Relative to the MILP, step earned 1.2\% more and the three controllers that price the carried half-interval 4.6\% to 4.9\% more. With its trust fixed at zero, IPR earned 1.8\% more than step, and 2-D DP run with IPR's online trust rule earned 0.2\% less than IPR.

\begin{figure}[!t]
\centering
\includegraphics[width=\columnwidth]{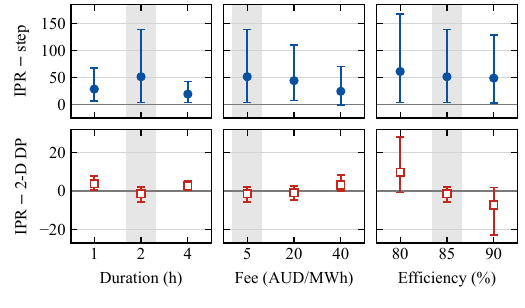}%
\caption{Battery sensitivity on four further development weeks in NSW1 and SA1 (56 region-days per setting). Each column varies one parameter from the shaded base case (2~h, 5~AUD/MWh, 85\% round-trip efficiency); means with 95\% intervals in AUD/(MW$\cdot$day).}
\label{fig:battery}
\end{figure}

\subsection{Ramp Timing, Settlement, and Battery Sensitivity}
With a 4-min ramp and a 1-min hold ($\omega=0.4$, as in the Texas example of~\cite{baldick2026tech}) applied in dispatch, settlement, and IPR, IPR $-$ step on the 238 development test region-days was 17.17~AUD/(MW$\cdot$day) [4.22, 29.24]. With the 5-min ramp, settling each interval's net energy at one MLF, as the operator does, changed IPR $-$ step by $-0.02$~AUD/(MW$\cdot$day). In Fig.~\ref{fig:battery}, the mean of IPR $-$ step was positive in all seven battery settings, and that of IPR $-$ 2-D DP in four.

\begin{table}[!t]
\caption{Reduction Conditions at the First Offer of 3744 Development Half-Hour Cycles}
\label{tab:conditions}
\centering
\footnotesize
\setlength{\tabcolsep}{3pt}
\begin{tabular}{@{}lrr@{}}
\toprule
Condition & Offers & \% \\
\midrule
Cleared first ramp correction-free & 3295 & 88.0 \\
All feasible first ramps correction-free & 1903 & 50.8 \\
Reduced and physical target sets equal & 3724 & 99.5 \\
\midrule
Conditions of Theorem~\ref{thm:bounds}(b), continuous suffix & 2427 & 64.8 \\
\bottomrule
\end{tabular}
\end{table}

\subsection{Reduction Conditions and Bounds}\label{sec:conditions}
Table~\ref{tab:conditions} reports how often the conditions of Section~\ref{sec:ipr} held at the first offer of each half-hour cycle on every third development test day in NSW1 and SA1 (78 region-days and 3744 offers), each region-day starting at 100~MWh, 0~MW, and full trust. A first ramp is correction-free unless it is a strict reversal, and the reduced and physical target sets are equal when the energy test admits the same targets for $z$ as for $(e,u)$. In 88.0\% of offers the cleared first ramp was correction-free, and these offers carried 91.7\% of IPR's first-interval net cash gain over step when both were scored from the same initial state. The reversal premium $B_t(u)$ of Theorem~\ref{thm:bounds}(a), divided by the 100-MW rating, had a median of 1.07 and a 95th percentile of 7.52~AUD/MW, and the continuous suffix problem met the conditions of Theorem~\ref{thm:bounds}(b) in 2427 offers (64.8\%). Over the 22\,386 scored decisions of these region-days, IPR's mean clipped loss \eqref{eq:loss} was 0.081, below the bound of 0.182 that \eqref{eq:trustbound} gives for the 288 decisions of a region-day.

\section{Conclusion}
Under linear-ramp settlement, the energy a battery carries into the next interval can be priced without the present power as a second DP state. The inventory position turns the dispatch recursion behind each offer into a step-energy recursion with adapted endpoint prices, so single-state storage solvers and threshold offers apply after a change of state variable and prices. On 1004 held-out NEM days, this single-state recursion earned 7.0\% more than step valuation in the mainland regions and was noninferior to two-dimensional DP at about a fifth of its CPU time. Future work will extend the reduction to ramp-rate limits, to joint offers of energy and frequency control ancillary services, and to batteries that share a connection limit.

\appendix[Proofs]

\begin{IEEEproof}[Proof of Proposition~\ref{prop:path}]
On a strict reversal from $a>0$ to $-b<0$, endpoint weighting counts $\omega ha$ and $\omega hb+(1-2\omega)hb$, and each exceeds the delivered energy of its direction (Section~\ref{sec:dispatch}) by $\omega hab/(a+b)=d_s$. Removing both excesses from the stored energy, weighted by $A_d$ and $A_c$, and from the cash, at the discharge rate $m_+p_s-c$ and the charge cost $m_-p_s+c$, gives \eqref{eq:zbal}--\eqref{eq:cash}; same-side ramps have $d_s=0$. On a reversal the ramp reaches zero before the hypothetical stop, so the stored energy at the crossing lies between its initial value and $z_{s-1}$, and from there it moves monotonically to $z_s$ at the next stop; on a same-side ramp it is monotone throughout. The box test interval by interval proves sufficiency, and the stop reserves give necessity.
\end{IEEEproof}

\begin{IEEEproof}[Proof of Theorem~\ref{thm:exact}]
At $T$, $e_T=z_T+\omega hg(x_T)$ turns the cash and the terminal value into $\omega h\phi_{p_T}(u)+F_T(x_T)+\nu z_T$. Suppose the claim holds at $s+1$. With zero corrections, \eqref{eq:zbal}--\eqref{eq:cash} give the stage cash $h[\omega\phi_{p_s}(u)+(1-\omega)\phi_{p_s}(x)]$ and the child value $\omega h\phi_{p_{s+1}}(x)+W_{s+1}(z-hg(x))$. The target is fixed when cleared, and $\phi_p(x)$ is affine in $p$, so $\Ex_s\phi_{p_{s+1}}(x)=\phi_{\bar p}(x)$ with $\bar p=\Ex_sp_{s+1}$, and the two terms in $x$ combine into $F_s(x)$. The set of feasible targets depends only on $z$, so maximizing gives \eqref{eq:reduced}.

For necessity, an admissible strict reversal has $d_s>0$, so vanishing corrections at every price require $\gamma=0$ and $\kappa\equiv0$; $\eta_c,\eta_d\le1$ then gives $\eta_c=\eta_d=1$, and the coefficients of $\kappa$ give $c=0$ and $m_+=m_-$. For the value converse, compare initial powers $0$ and $-a$ at the same small $z>0$ and sufficiently high prices, where the largest feasible target is optimal; the values adjusted for the initial power differ by $d(-a,x)\{\kappa(p)+\gamma[(1-\omega)(m_+p-c)/A_d+\omega\nu]\}$. Near $\Emax$ at sufficiently negative prices, the adjusted values at initial powers $0$ and $a$ differ by $d(a,-b)\{\kappa(p)+\gamma[(1-\omega)(m_-p+c)/A_c+\omega\nu]\}$. If $\gamma>0$, vanishing price coefficients in both force $m_+/A_d=m_-/A_c$, and the first price coefficient then equals $-\omega\gamma m_+/A_d\ne0$. Hence $\gamma=0$, and $\kappa\equiv0$.
\end{IEEEproof}

\begin{IEEEproof}[Proof of Proposition~\ref{prop:switch}]
With the continuation fixed, the value of $x_i$ at trial price $p$ is $h(1-\omega)\phi_p(x_i)+h\omega\phi_{q_\rho}(x_i)+W_{s+1}(z_i)$ plus terms common to both targets. On side $\sigma$, $\phi_p$ has slope $m_\sigma p-\sigma c$ in $x$, so the difference is $h\Delta x[(1-\omega)(m_\sigma p-\sigma c)+\omega(m_\sigma q_\rho-\sigma c)]+\Delta W$, which equals the stated gain by \eqref{eq:theta}. It increases in $p$ with slope $hm_\sigma\Delta x(1-\omega\rho)>0$ and vanishes at \eqref{eq:switch}. For any initial power, the delivered power increases pointwise with the target over times of positive length, and the coefficient of $p$ in the cash, $m_+$ times the discharged energy minus $m_-$ times the charged energy, increases with the delivered power. The carried energy adds $(1-\rho)\omega h(m_+x^+-m_-x^-)$, nondecreasing in $x$ for $\rho\le1$. Hence $S_x$ increases strictly in $x$, and a maximizer of lines with increasing slopes is nondecreasing in $p$.
\end{IEEEproof}

\begin{IEEEproof}[Proof of Theorem~\ref{thm:bounds}]
(a) Adding $\lambda_s$ times each balance \eqref{eq:zbal} to the physical path value gives $\lambda_tz+\sum_s[(\lambda_{s+1}-\lambda_s)z_s+\pi_s(x_s)+\Gamma_sd_s]$. Bounding each stored-energy term by its maximum over $[0,\Emax]$ and maximizing the power terms, centered at $\pi^*_s=\max_{\mathcal X_s}\pi_s$, gives $U_t\le C+\sum_s\pi^*_s+B_t(u)$ with $C=\lambda_tz+\Emax\sum_s(\lambda_{s+1}-\lambda_s)^+$. The LP admits every split with a single nonzero power, so each $\pi^*_s$ is at most the corresponding LP stage maximum, and LP duality gives $\WLP_t$ as $C$ plus the sum of those maxima. (b) Under the conditions $W_s$ is nondecreasing in stored energy, because a charge that would overflow can be reduced to fill exactly. In the physical first step, a maximizer of the reduced problem reaches a successor position at least as large as the reduced one because $\gamma d\ge0$; discharge cannot overflow, and an overflowing charge is reduced toward zero. With $\kappa(p_s)\ge0$ the first-step value is at least $W_s(z)$, and induction gives $W_t\le J_t$; feasibility gives $J_t\le U_t$. From a split with simultaneous powers, removing $\eta_c\eta_d\delta$ of discharge and $\delta$ of charge keeps the energy draw and changes the stage value by a positive multiple of $\delta[m_-p^*_s+c-\eta_c\eta_d(m_+p^*_s-c)]\ge0$, so $\WLP_t=W_t$, and (a) gives the upper bound. (c) Along a chain the objective of \eqref{eq:premium} equals $\sum_s\psi_s(x_{s-1},x_s)-L_T(x_T)/2\le\sum_s\beta_s$, and $d\le\omega hP/2$.
\end{IEEEproof}

\begin{IEEEproof}[Proof of Theorem~\ref{thm:trust}]
Let $Z_0=\rho_1$ and $Z_j=\min\{1,Z_{j-1}+\alpha(\varepsilon-\ell_j)\}$ be the state after the first $j$ losses. Each update lowers $Z$ by at most $\alpha(1-\varepsilon)$. If $\ell_j>0$, the trust used at decision $j$ was positive, so the state it read was positive, and at most $d_{\mathrm{fb}}$ updates separate that state from $Z_j$; hence $Z_j\ge-d_{\mathrm{fb}}\alpha(1-\varepsilon)$. If $\ell_j=0$, then $Z_j\ge Z_{j-1}$. Induction from $Z_0\ge0$ gives $Z_j\ge-d_{\mathrm{fb}}\alpha(1-\varepsilon)$ for every $j$. The cap gives $Z_j-Z_{j-1}\le\alpha(\varepsilon-\ell_j)$, and summing to $N$ gives $\alpha\sum_j\ell_j\le N\alpha\varepsilon+\rho_1+d_{\mathrm{fb}}\alpha(1-\varepsilon)$.
\end{IEEEproof}

\section*{Acknowledgment}
During the preparation of this work, the authors used Claude and ChatGPT to assist with polishing, coding, and editing throughout the manuscript. After using these tools, the authors reviewed and edited the content as needed and take full responsibility for the content of the publication.

\bibliographystyle{IEEEtran}
\bibliography{refs}

\end{document}